\documentclass[cameraready]{Interspeech}

\title{Speaker Separation via Audio Language Modeling}

\author[affiliation={1}, equalcontribution]{Luca}{Lanzendörfer}
\author[affiliation={1}, equalcontribution]{Constantin}{Pinkl}
\author[affiliation={1}]{Florian}{Grötschla}
\author[affiliation={1}]{Roger}{Wattenhofer}

\address{
  $^1$ ETH Zürich, Switzerland
}

\email{\{lanzendoerfer, cpinkl, fgroetschla, wattenhofer\}@ethz.ch}

\keywords{speaker separation, diarization, multi-speaker, audio language model}

\usepackage{comment}
\usepackage{multirow} 
\usepackage{cleveref}

\begin{document}

\maketitle

\begin{abstract}
We propose LlaSep, an autoregressive approach for speaker separation. LlaSep uses discrete audio tokens with a causal language model to generatively separate mixed speech signals. Unlike existing methods that rely on continuous spectral representations and task-specific components our system operates entirely in the discrete token domain. LlaSep generates per-speaker codec token streams in a single decoding pass, conditioned on the tokenized mixture and semantic features from a pretrained speech encoder. LlaSep is trained via supervised fine-tuning on ground-truth speaker tokens from a large-scale synthetic multilingual conversation dataset spanning seven languages and 15k hours. Evaluation on LibriCSS and CallHome demonstrates competitive separation and diarization performance and substantially higher audio quality compared to previous baselines, demonstrating that token-level language modeling is a viable paradigm for multi-speaker speech processing.
\end{abstract}

\section{Introduction}
\label{sec:intro}

Speaker separation, the task of recovering individual speech signals from a
mixture, is a core problem in multi-speaker speech processing. Real conversations are highly intermittent, alternating between silence, single-speaker regions, and overlapping speech, the latter of which remains a major failure mode for downstream tasks such as ASR~\cite{he2025survey}. Once clean per-speaker streams are available, speaker attribution (i.e., diarization) can be derived directly from the non-silent regions, making high-quality separation an interesting alternative for robust multi-speaker diarization and understanding.

Historically, separation pipelines have operated on continuous
time-frequency representations, relying on specialized components such as mask estimation networks~\cite{Luo2018ConvTasNetSI}, permutation-invariant objectives~\cite{shinseparate, subakan2021attention}, and clustering-based post-processing~\cite{hershey2016deep}. Methods such as Conv-TasNet~\cite{Luo2018ConvTasNetSI} and SepFormer~\cite{subakan2021attention} have advanced the state-of-the-art on waveform-level separation, but remain bound to continuous signal representations and task-specific architectures.

Recent progress in neural audio codecs provides an alternative abstraction. Models such as SoundStream~\cite{zeghidour2021soundstream} and EnCodec~\cite{defossez2022highfi} learn to compress audio into discrete token sequences via residual vector quantization, and current speech codecs offer compact, high-fidelity tokenizations that make speech amenable to large language model (LLM)-based sequence modeling~\cite{kumar2023high, siuzdak2024snac}. These discrete representations have already enabled LLM-based approaches to speech synthesis~\cite{Wang2023NeuralCL, du2024cosyvoice}, music generation~\cite{agostinelli2023musiclm, copet2023simple}, and audio understanding~\cite{lanzendorfer2025bootstrapping, tangsalmonn} by treating audio tokens analogously to text tokens. However, despite promising results on single-stream generation tasks, applying causal language models to multi-speaker separation remains largely unexplored.

In this work, we cast multi-speaker separation as an autoregressive token generation problem. Given a tokenized mixture of up to $N{=}4$ speakers, a causal language model generates per-speaker token streams in sequence, performing speaker separation in a single decoding pass. The model is trained via supervised fine-tuning on ground-truth per-speaker codec tokens from a large-scale synthetic multilingual conversation dataset, using a pretrained multilingual speech language model as the backbone and semantic features from a frozen Whisper encoder as conditioning.

\noindent Our contributions can be summarized as follows:
\begin{itemize}
    \item We introduce LlaSep, an autoregressive speaker separation model that operates entirely in the discrete token domain, generating per-speaker codec streams from a single tokenized mixture of up to 4 speakers.
    \item To train LlaSep, we build MLSEE-Conversation, a synthetic dataset containing 15k hours of conversations built from the MLS~\cite{Pratap2020MLSAL}, Emilia~\cite{emilia}, and EuroSpeech~\cite{pfisterer2025eurospeech} datasets.
    \item To further research in autoregressive speaker separation, we open-source the codebase, model checkpoint, and MLSEE-Conversation dataset.
\end{itemize}
\begin{figure*}[t] %
    \centering
    \includegraphics[width=1.0\linewidth]{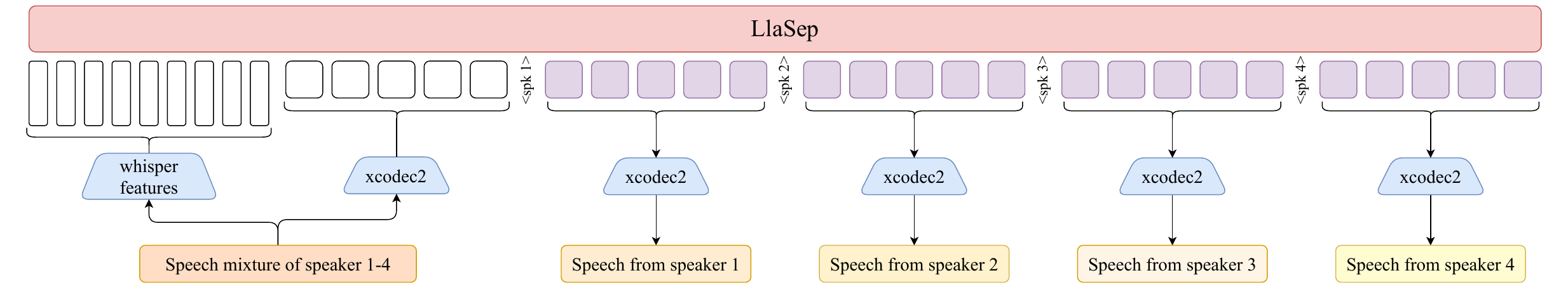}
    \caption{Architecture of LLaSep, a token-level language model for joint diarization and separation built directly on the LLaSA (LLaMA-based) architecture. Supporting up to 4 speakers but can be trained to support an arbitrary number of speakers. Speech snippets of up to four speakers are combined into one mixture signal during training. The mixture signal is embedded using features extracted from the Whisper encoder together with the Xcodec2 token sequence. The underlying LLaSA-1B backbone is teacher-forced on the purple output tokens during training. During inference the model generates the speech segments of each speaker autoregressively.}
    \label{fig:model_arch}
\end{figure*}
\section{Related Work}
\label{sec:related}

\subsection{Speaker Separation}
Speaker separation has progressed from deep clustering~\cite{Hershey2016DeepClustering} and permutation invariant training (PIT)~\cite{Yu2016PermutationIT} to time-domain methods such as Conv-TasNet~\cite{Luo2018ConvTasNetSI} and its dual-path extension DPRNN~\cite{Luo2019DualPathRE}, as well as attention-based architectures such as SepFormer~\cite{subakan2021attention}. On the diarization side, the field has moved from clustering-based pipelines combining voice activity detection, speaker embeddings, and agglomerative clustering~\cite{bredin23_interspeech} to end-to-end neural approaches that directly predict frame-level speaker activities~\cite{Fujita2019Interspeech, horiguchi20_interspeech}. Because separation and diarization share underlying structure, joint formulations such as TS-SEP~\cite{Boeddeker2024feb} have been explored, conditioning mask estimation on speaker embeddings to produce both speaker activity estimates and separated signals. However, all of these methods operate on continuous spectral or waveform representations and rely on task-specific components. More recently, TokenSplit~\cite{erdogantokensplit} demonstrated speech separation and recognition using discrete codec tokens within a single encoder-decoder Transformer, and TSELM~\cite{tang2025tselm} applied language models to target speaker extraction over discrete representations. However, TokenSplit trains a task-specific model from scratch rather than leveraging a pretrained language model, and TSELM requires a speaker enrollment embedding, limiting it to extracting one known speaker at a time.

\subsection{Neural Audio Codecs}
Neural audio codecs learn to compress waveforms into discrete token sequences via residual vector quantization (RVQ). SoundStream~\cite{zeghidour2021soundstream} introduced a convolutional encoder-decoder with RVQ paradigm, and EnCodec~\cite{defossez2022highfi} extended it with improved training objectives and a lightweight Transformer for further compression. More recently, X-Codec~\cite{ye2024codecdoesmatterexploring} demonstrated that integrating semantic features from a pretrained self-supervised model such as WavLM~\cite{Chen2021WavLMLS} into the quantization pipeline yields tokens that better preserve content information, making them more suitable for downstream language modeling. Its successor, XCodec2~\cite{ye2025llasa}, provides a single-codebook tokenization with a vocabulary of 65k entries at 50~tokens per second, balancing reconstruction fidelity with a compact token sequence ideal for language models.

\subsection{Language Models for Audio}
The availability of high-quality discrete audio tokens has enabled language-model-based approaches to speech generation. AudioLM~\cite{Borsos2022AudioLMAL} first showed that hierarchical token prediction over semantic and acoustic tokens can generate coherent speech continuations without any text supervision. VALL-E~\cite{Wang2023NeuralCL} was the first to cast text-to-speech as conditional codec language modeling, demonstrating zero-shot speaker adaptation from a 3-second prompt, with VALL-E~X~\cite{Zhang2023SpeakFL} extending this to cross-lingual synthesis. LLaSA~\cite{ye2025llasa} simplified this further by using a single-layer scalar quantization codec (XCodec2) and a standard Llama~\cite{Touvron2023LLaMAOA} architecture, showing that scaling both training and inference compute yields consistent improvements in speech naturalness. Whisper~\cite{pmlr-v202-radford23a}, while not an audio generative model, provides robust multilingual speech representations that have been widely adopted as conditioning features. Despite these advances in single-stream generation, applying causal language models to blind multi-speaker separation, where the model must disentangle all overlapping sources from a single tokenized mixture without enrollment, remains unexplored. Our work bridges this gap by recasting speaker separation as autoregressive token generation from a pretrained speech language model.

\section{Method}
\label{sec:method}

\subsection{LlaSep Architecture}
\smallskip
\noindent \textbf{Overview.}
Our approach takes a multi-speaker audio mixture, encodes it into discrete tokens as well as continuous Whisper embeddings, and generates separated per-speaker token streams using a causal language model (cf.~\Cref{fig:model_arch}). The pipeline consists of three components: (i)~a discrete audio tokenizer, (ii)~a semantic conditioning module using Whisper, and (iii)~an autoregressive language model.

\begin{table*}[t!]
  \centering
  \caption{Performance comparison on the LibriCSS benchmark across different overlap ratios. 0\% overlap with short inter-utterance silence (0S) and 0\% overlap with long silence (0L). The metrics cover diarization accuracy (DER), perceptual quality (DNSMOS), and separation fidelity (ScoreQ). We find that LlaSep overall outperforms previous approaches.}
\label{tab:libricss_quality}
  \begin{tabular*}{\textwidth}{@{\extracolsep{\fill}}llccccccc}
    \toprule
    \textbf{Metric} & \textbf{Model} & \textbf{0S} & \textbf{0L} & \textbf{10} & \textbf{20} & \textbf{30} & \textbf{40} & \textbf{Avg} \\
    \midrule
    \multirow{4}{*}{DER (\%) $\downarrow$}
      & PixIT        & 39.03  & 21.66  & 34.86  & 34.65  & 34.61  & 32.31  & 32.65  \\
      & SepFormer    & 138.98 & 160.03 & 120.07 & 109.43 & 95.46  & 83.98  & 117.99 \\
      & SepReformer  & 107.80 & 117.30 & 91.54  & 82.27  & 71.72  & 56.22  & 87.81  \\
      & LlaSep (ours)& \textbf{21.91} & \textbf{18.57} & \textbf{24.79} & \textbf{26.85} & \textbf{20.96} & \textbf{27.52} & \textbf{23.43} \\
    \midrule
    \multirow{4}{*}{DNSMOS-OVRL $\uparrow$}
      & PixIT        & 2.59 & 2.50 & 2.49 & 2.57 & 2.65 & 2.58 & 2.56 \\
      & SepFormer    & 2.45 & 2.16 & 2.45 & 2.55 & 2.56 & 2.57 & 2.46 \\
      & SepReformer  & 2.66 & 2.45 & 2.66 & 2.72 & 2.69 & 2.74 & 2.65 \\
      & LlaSep (ours)& \textbf{3.12} & \textbf{3.06} & \textbf{3.11} & \textbf{3.14} & \textbf{3.17} & \textbf{3.19} & \textbf{3.13} \\
    \midrule
    \multirow{4}{*}{ScoreQ-NR $\uparrow$}
      & PixIT        & 2.10 & 2.24 & 2.05 & 2.08 & 2.10 & 2.22 & 2.13 \\
      & SepFormer    & 1.90 & 1.74 & 1.83 & 2.07 & 1.87 & 1.84 & 1.87 \\
      & SepReformer  & 2.33 & 2.07 & 2.31 & 2.56 & 2.37 & 2.39 & 2.34 \\
      & LlaSep (ours)& \textbf{3.80} & \textbf{3.70} & \textbf{3.99} & \textbf{4.03} & \textbf{4.06} & \textbf{4.11} & \textbf{3.95} \\
    \midrule
    \multirow{4}{*}{ScoreQ-Ref $\downarrow$}
      & PixIT        & 1.16 & 1.10 & 1.18 & 1.19 & 1.20 & 1.15 & 1.17 \\
      & SepFormer    & 1.10 & 1.10 & 1.16 & 1.10 & 1.17 & 1.21 & 1.14 \\
      & SepReformer  & 0.91 & 0.95 & 0.97 & 0.90 & 0.94 & 0.98 & 0.95 \\
      & LlaSep (ours)& \textbf{0.37} & \textbf{0.39} & \textbf{0.36} & \textbf{0.36} & \textbf{0.37} & \textbf{0.39} & \textbf{0.37} \\
    \bottomrule
  \end{tabular*}
\end{table*}

\smallskip
\noindent \textbf{Audio Tokenization.}
We use XCodec2 as the audio tokenizer. Given a waveform sampled at 16\,kHz, XCodec2 encodes it into a sequence of integer tokens drawn from a vocabulary of size $V = 65\,536$ at a framerate of 50 Hz. For an 8-second segment, this yields a sequence of 400 tokens per source. Both the input mixture and individual speaker sources are tokenized independently. The XCodec2 decoder reconstructs waveforms from generated token sequences at inference time.

\smallskip
\noindent \textbf{Semantic Conditioning.}
To provide semantic guidance for separation, we extract embeddings from a Whisper-small encoder and project them into the hidden dimension of the audio-language model via a learned linear projection:
\begin{align}
    \mathbf{h}_{\text{sem}} = \mathbf{W}_{\text{proj}} \cdot \text{Whisper}(\mathbf{x})
\end{align}
where $\mathbf{x}$ denotes the input audio signal. During training, the Whisper encoder receives the sum of clean source signals. During inference, it receives the mixture signal directly.

\smallskip
\noindent \textbf{Language Model Backbone.}
We use LLaSA-1B-Multilingual~\cite{ye2025llasa}, a causal decoder-only transformer, as the backbone. Since LLaSA already operates over XCodec2 tokens, we only extend the embedding layer with special speaker delimiter tokens that mark per-speaker output regions. The Whisper projection embeddings are injected into the sequence at the corresponding positions before the speaker output regions. The model generates up to $K = 4$ speaker token streams autoregressively, conditioned on the mixture tokens and semantic embeddings as a prefix.

\smallskip
\noindent \textbf{Training: Supervised Fine-Tuning.}
The model is trained with a standard cross-entropy loss on the ground-truth speaker token sequences. The loss is computed only over the speaker output tokens; mixture tokens and Whisper embeddings in the prefix are masked from the loss:
\begin{align}
    \mathcal{L}_{\text{SFT}} = -\sum_{k=1}^{K} \sum_{t=1}^{T} \log p_\theta(s^k_t \mid s^k_{<t}, \mathbf{c})
\end{align}
where $\mathbf{c}$ represents the conditioning context (mixture tokens and Whisper embeddings) and $\theta$ denotes the model parameters.

\subsection{MLSEE-Conversation Dataset}
\label{sec:data}

To train LlaSep we construct MLSEE-Conversation, a large-scale synthetic multi-speaker conversation dataset derived from three multilingual speech corpora: MLS~\cite{Pratap2020MLSAL}, Emilia~\cite{emilia}, and EuroSpeech~\cite{pfisterer2025eurospeech}. The dataset comprises approximately 6.9 million 8-second conversation samples, each tokenized into a fixed-length sequence of 400 XCodec2 tokens.

\begin{figure}[t!]
    \centering
    \includegraphics[width=\columnwidth]{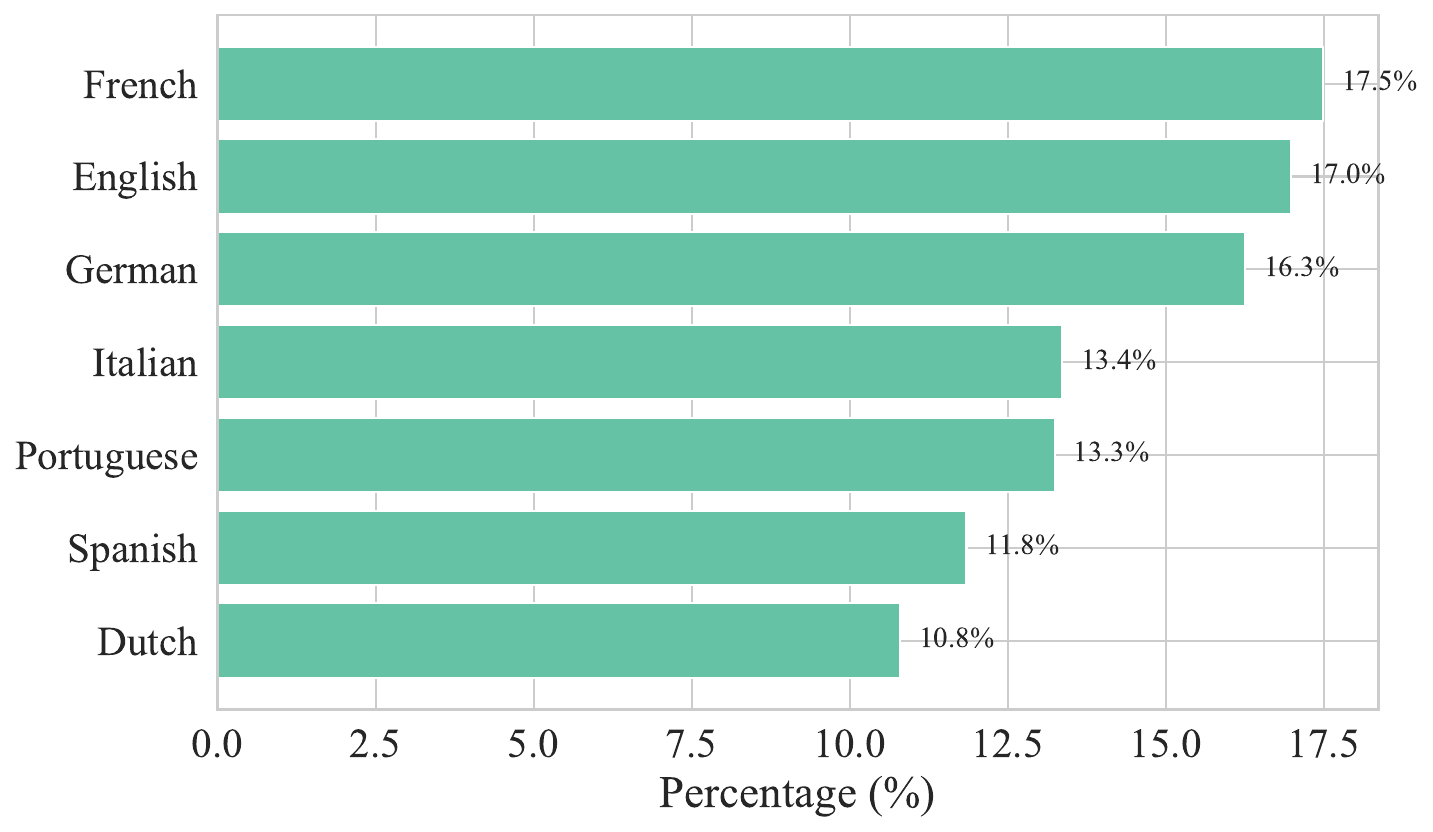}
    \caption{Language distribution across all speaker slots in MLSEE-Conversation.}
    \label{fig:language_dist}
\end{figure}

\smallskip
\noindent \textbf{Source Data and Languages.}
The MLS dataset contributes the large majority of source utterances (89.0\%), with smaller contributions from Emilia (7.5\%) and EuroSpeech (3.5\%). Seven languages are represented with roughly balanced coverage (cf.~\Cref{fig:language_dist}). Conversations are predominantly monolingual (98.9\%) of samples have all speakers in the same language and the remaining 1.1\% form multilingual mixtures.

\smallskip
\noindent \textbf{Conversation Generation.}
Speakers are randomly sampled per conversation, and each sample is synthesized according to one of four generation methods that control conversational dynamics:
\begin{itemize}
    \item \textbf{Normal} (55.1\%): Sequential turn-taking where each speaker is conditioned on the previous speaker's offset, with gaussian distributed segment durations, producing naturally flowing conversations with realistic turn transitions.
    \item \textbf{Erlang} (21.4\%): Each speaker's activity is sampled independently with Erlang-distributed segment durations, without conditioning on other speakers. This leads to more frequent overlap and a more balanced distribution of up to 4 speaker mixtures.
    \item \textbf{Main+interrupts} (16.6\%): One dominant speaker with randomly sampled interruptions from other speakers.
    \item \textbf{Full overlap} (6.9\%): All speakers active simultaneously, representing the most challenging separation scenario.
\end{itemize}
Most conversations in the dataset feature 2 active speakers (69.3\%), followed by 1 speaker (15.5\%), 3 speakers (7.8\%), and 4 speakers (7.4\%). Individual source waveforms are normalized to a target loudness via LUFS normalization, mixed at 16\,kHz with smooth fade-in/out transitions, and peak-normalized. Sources are reordered by onset time to provide a canonical speaker ordering.

\smallskip
\noindent \textbf{Dataset Statistics.}
The final combined dataset
(train \& test set)
contains over 15k hours split into 6.8M samples where 14k hours are in train split with 19k speakers and 1k hours in the test with 5k speakers split.
The speaker sets of both splits are disjoint.
Per-sample metadata includes XCodec2 tokens for the mixture and each source, per-speaker language labels, speaker identifiers, signal-to-noise ratios, and the generation method.

\section{Experiments}
\label{sec:experiments}

\subsection{Setup}

\smallskip
\noindent \textbf{Evaluation Metrics.}
We evaluate along three axes: diarization accuracy via diarization error rate (DER)~\cite{lanzendorfer2025benchmarking}, perceptual audio quality via DNSMOS~\cite{reddy2022dnsmos}, and separation fidelity via ScoreQ~\cite{ragano2024scoreq} in both no-reference (ScoreQ-NR) and reference-based (ScoreQ-Ref) modes.

\begin{table}[t]
  \centering
 \caption{Evaluation on the held-out test split of the MLSEE-Conversation dataset, restricted to samples with up to \textbf{2 speakers}. This subset allows for direct comparison against baselines with fixed output channels (SepFormer, SepReformer). LlaSep (ours) operates on the discrete token domain, while baselines operate on continuous representations.}
\label{tab:results_2_speaker}
  \begin{tabular}{lcccc}
    \toprule
    \textbf{Metric} & \textbf{PixIT} & \textbf{SepRef.} & \textbf{SepF.} & \textbf{Ours} \\
    \midrule
    DER (\%) $\downarrow$       & 63.80  & 136.19 & 99.21  & \textbf{28.11} \\
    \midrule
    DNSMOS-SIG $\uparrow$  & 2.55 & 2.68 & 2.79 & \textbf{3.33} \\
    DNSMOS-BAK $\uparrow$  & 3.27 & 3.32 & 3.41 & \textbf{4.02} \\
    DNSMOS-OVRL $\uparrow$ & 2.23 & 2.30 & 2.41 & \textbf{3.04} \\
    DNSMOS-P.808 $\uparrow$& 3.07 & 2.83 & 3.41 & \textbf{3.34} \\
    \midrule
    ScoreQ-NR $\uparrow$   & 1.44 & 1.37 & 1.58 & \textbf{3.41} \\
    ScoreQ-Ref $\downarrow$ & 1.21 & 1.09 & 0.98 & \textbf{0.42} \\
    \bottomrule
  \end{tabular}
\end{table}

\smallskip
\noindent \textbf{Benchmark.}
We compare against three baselines: PixIT~\cite{kalda2024pixit}, a joint diarization and separation pipeline, as well as SepReformer~\cite{shinseparate} and SepFormer~\cite{subakan2021attention}, both mask-based separation models. Evaluation is conducted on three benchmarks: the held-out test split of our proposed MLSEE-Conversation dataset, LibriCSS~\cite{chen2020continuous}, and the English and German subsets of CallHome.\footnote{\url{https://huggingface.co/datasets/talkbank/callhome}} For CallHome, ground-truth source stems are not available, so we omit ScoreQ-Ref.
All models operate on fixed-length audio chunks, segmented using SileroVAD~\cite{SileroVAD} (8s for LlaSep, SepFormer, SepReformer, and 5s for PixIT).

\begin{table}[t]
  \centering
 \caption{Evaluation on MLSEE-Conversation test set with up to \textbf{4 speakers}. Comparison is restricted to PixIT, as the other baselines are limited to fixed two-speaker outputs.}
\label{tab:results_4_speaker}
  \begin{tabular}{lcc}
    \toprule
    \textbf{Metric} & \textbf{PixIT} & \textbf{Ours} \\
    \midrule
    DER (in \%) $\downarrow$       & 58.22  & \textbf{43.79} \\
    \midrule
    DNSMOS-SIG $\uparrow$  & 2.78 & \textbf{3.27} \\
    DNSMOS-BAK $\uparrow$  & 3.59 & \textbf{4.03} \\
    DNSMOS-OVRL $\uparrow$ & 2.45 & \textbf{2.99} \\
    DNSMOS-P.808 $\uparrow$& 3.04 & \textbf{3.22} \\
    \midrule
    ScoreQ-NR $\uparrow$   & 1.36 & \textbf{3.41} \\
    ScoreQ-Ref $\downarrow$ & 1.18 & \textbf{0.56} \\
    \bottomrule
  \end{tabular}
\end{table}

\smallskip
\noindent \textbf{Implementation Details.}
The Whisper-small encoder is frozen and only a linear projection layer is trained alongside the LM parameters. We train with AdamW~\cite{loshchilovdecoupled} on our MLSEE-Conversation dataset for 3 epochs. At inference, we generate 20 samples and compute the mean to account for nondeterministic behavior of sampling-based audio language models.

\subsection{Results}
\label{sec:results}

\begin{table}[t]
  \centering
  \caption{Zero-shot evaluation on CallHome (English and German subsets), representing real-world telephone conversations. \textit{ScoreQ-Ref} is omitted due to the unavailability of clean ground-truth source signals for this dataset. Best results in \textbf{bold}.}
\label{tab:callhome_results}
  \begin{tabular}{lcccc}
    \toprule
    \textbf{Metric} & \textbf{PixIT} & \textbf{SepRef.} & \textbf{SepF.} & \textbf{Ours} \\
    \midrule
    DER (\%) $\downarrow$       & \text{30.20} & 65.98 & 79.61 & \textbf{24.84} \\
    \midrule
    DNSMOS-SIG $\uparrow$  & 2.67 & 2.63 & 2.66 & \textbf{3.41} \\
    DNSMOS-BAK $\uparrow$  & 3.09 & 3.03 & 2.94 & \textbf{3.97} \\
    DNSMOS-OVRL $\uparrow$ & 2.26 & 2.17 & 2.14 & \textbf{3.09} \\
    DNSMOS-P.808 $\uparrow$& \text{2.80} & 2.76 & 2.73 & \textbf{2.94} \\
    \midrule
    ScoreQ-NR $\uparrow$   & 1.64 & 1.68 & 1.68 & \textbf{2.80} \\
    \bottomrule
  \end{tabular}
\end{table}

\smallskip
\noindent \textbf{Evaluation on LibriCSS.}
Table~\ref{tab:libricss_quality} presents results across all overlap conditions.
LlaSep achieves the lowest average DER (23.43\%), outperforming PixIT (32.65\%) and the mask-based baselines, which exceed 85\% DER due to their fixed two-output design creating spurious streams when fewer speakers are active.
LlaSep also leads on all perceptual quality metrics (DNSMOS, ScoreQ-NR, ScoreQ-Ref).
The large quality advantage reflects a fundamental difference in how the separated signals are produced. The baselines recover speaker signals by operating on continuous representations of the original mixture, via time-frequency masking (SepFormer, SepReformer) or MixIT-based~\cite{wisdom2020unsupervised} source estimation (PixIT), which preserves the input waveform but can result in leaking residual interference and introducing processing artifacts. In contrast, LlaSep generates each speaker stream from scratch via the token stream which is then decoded, producing perceptually clean audio by construction. The trade-off is that the generated speech is not a literal reproduction of the source, but content fidelity depends entirely on the codec's reconstruction quality and the language model's token accuracy.

\smallskip
\noindent \textbf{MLSEE-Conversations results.}
Tables~\ref{tab:results_2_speaker} and~\ref{tab:results_4_speaker} report results on held-out synthetic conversations. LlaSep leads across all metrics in both settings, though performance degrades with increasing speaker count: DER rises from 28.11\% (2 speakers) to 43.79\% (4 speakers). This is expected, as each additional speaker stream lengthens the output sequence and compounds error propagation during autoregressive decoding. Despite this degradation, LlaSep still outperforms PixIT in the 4-speaker setting, and unlike the mask-based baselines, does not require architectural changes to handle variable speaker counts.

\smallskip
\noindent \textbf{CallHome results.}
On real telephone conversations (cf.~\Cref{tab:callhome_results}), PixIT achieves the second best DER (30.20\%) with LlaSep outperforms with (24.84\%), additonally, LlaSep produces substantially higher-quality separated audio (e.g., DNSMOS-OVRL: 3.09 vs.\ 2.26).
That LlaSep leads on both diarization accuracy and audio quality despite being trained exclusively on synthetic data suggests strong domain transfer from our MLSEE-Conversation dataset to real telephone speech. This is achieved using only synthetic training data, without exposure to any real conversational speech, further underscoring the quality of our synthetic dataset. Incorporating more naturalistic turn-taking during data generation could further widen this gap.

\section{Conclusion}
We presented LlaSep, an autoregressive speaker separation model capable of achieving high perceptual separation quality and competitive diarization accuracy.
A key practical advantage of the autoregressive formulation is that speaker count is implicitly handled by the generation process, allowing it to easily extend to an arbitrary number of speakers and avoid the fixed-output limitation that can cause issues with mask-based methods.

\section{Generative AI Use Disclosure}
Generative AI tools were used to assist with polishing the manuscript, writing code for the experiments, and beautifying figures. All outputs were reviewed and verified by the authors, who take full responsibility for the content of this paper.

\bibliographystyle{IEEEtran}
\bibliography{mybib}

\end{document}